**RESEARCH ARTICLE**

# A Lightweight Blockchain-Assisted Trust-Aware Federated Learning Framework for IoT Intrusion Detection

**Chen Yuyin[1], Mohammad Riyaz Belgaum[2], Saad Ahmed Sazan[1] and Mahdi H. Miraz [1,3,4,*]**

[1]*School of Computing and Data Science, Xiamen University Malaysia, Malaysia*
[2]*Faculty of Computer Studies, Arab Open University – Bahrain, UK*
[3]*School of Computing, Wrexham University, UK*
[4]*Faculty of Computing, Engineering & Science, University of South Wales, UK*

***Corresponding author:** Mahdi H. Miraz, School of Computing and Data Science, Xiamen University Malaysia, Malaysia, School of Computing, Wrexham University, UK and Faculty of Computing, Engineering & Science, University of South Wales, UK. Email: m.miraz@ieee.org

**Abstract:** Federated intrusion detection for Internet of Things (IoT) environments must address heterogeneous client data, malicious updates, auditability and operational overhead while retaining local training data. However, these factors are often evaluated separately, leaving limited evidence on their interaction within a unified lightweight workflow. This study designs and evaluates BC-TrustFedIDS, a blockchain-assisted trust-aware federated learning prototype for binary intrusion detection on NSL-KDD and CICIDS2017. The principal defense comparison uses ten matched seeds across Dirichlet $\alpha = 1.0$, 0.5 and 0.1 conditions to compare FedAvg, coordinate-wise Median, P4P and BC-TrustFedIDS under 30% binary label flipping. Performance was scenario-dependent, and severe $\alpha = 0.1$ conditions exhibited substantial seed-level variability. Configuration-level sensitivity experiments further showed that jointly varying six trust parameters substantially changed client filtering and fallback behaviour, while paired endpoint-F1 intervals remained wide. A no-persistent-trust ablation likewise changed client treatment, although its paired F1 effects remained uncertain at ten seeds. For blockchain-assisted recording, commitment mode replaced serialised local-model arguments of 5,576 B for CICIDS2017 and 8,008 B for NSL-KDD with a 32-B SHA-256 digest argument. These results support prototype-level evaluation of detection, poisoning mitigation, client treatment and auditability, subject to simulated clients, one attack family, coupled label-and-quantity heterogeneity, the prepared CICIDS2017 split and local EthereumTester execution.

**Keywords:** blockchain, data poisoning, federated learning, IoT intrusion detection, trust-aware aggregation

## 1. Introduction

### 1.1 Background and research motivation

The Internet of Things (IoT) consists of large numbers of heterogeneous and resource-constrained devices operating with different hardware capabilities, communication technologies and security requirements, which creates substantial challenges for protecting distributed IoT environments [1], [2]. Intrusion detection systems (IDSs) based on machine learning and deep learning have, therefore, been widely investigated for identifying anomalous and malicious network behaviour [1]. However, conventional centralised learning requires distributed traffic data to be collected and processed at a central server, which can increase communication overhead and raise data-privacy concerns in large-scale IoT deployments [2].

Federated learning (FL) provides an alternative in which participating clients locally train the models and exchange model updates rather than raw training data [2]. Nevertheless, FL does not eliminate the effects of heterogeneous client data. Non-independent and identically distributed (non-IID) data can produce disparities in client distributions and local updates, affecting communication efficiency, convergence, and global-model performance [3]. FL is also vulnerable to poisoning attacks in which compromised clients manipulate local data or model updates to influence the global model [4]. Under non-IID conditions, benign updates may naturally diverge and resemble adversarial behaviour, making malicious-update identification more difficult [5].

Robust aggregation and client-reliability mechanisms have consequently been investigated to reduce the influence of unreliable updates [4], [5]. Reputation-based approaches further allow client reliability to influence aggregation decisions across the learning process [6]. However, identifying suspicious behaviour and maintaining an auditable record of that behaviour are different functions.

Blockchain-assisted FL can provide immutable and traceable records of model-related transactions and participant activities [7]. In IoT intrusion detection, Hierarchical Blockchain-based Federated Learning (HBFL) demonstrated that a permissioned blockchain and smart contracts can support collaborative federated IDS operation while maintaining transactional audit records [8]. At the same time, blockchain introduces storage, computation and transaction-processing costs, and blockchain alone cannot guarantee the reliability of model information produced off-chain [6], [7].

Recent studies, therefore, address important but different parts of this problem. HBFL focuses on blockchain-supported collaborative IoT intrusion detection and workflow auditing [8]; P4P investigates poisoning defence for federated IoT intrusion detection under non-IID data [5]; and T-BFL combines blockchain-assisted FL with reputation-based aggregation and evaluates poisoning resilience and system efficiency on general learning benchmarks [6]. These studies motivate a controlled evaluation of how federated IDS performance, non-IID heterogeneity, label-flipping malicious clients, robust and trust-aware aggregation and blockchain-assisted audit recording interact within the same experimental workflow.

Accordingly, this study designs and evaluates BC-TrustFedIDS, a lightweight blockchain-assisted trust-aware federated learning prototype for IoT intrusion detection. The framework preserves the original scope of this study by comparing centralised and federated training, IID and Dirichlet-based non-IID client distributions, benign and label-flipping malicious-client conditions, FedAvg, coordinate-wise Median and trust-robust aggregation, with a separate matched comparison against the recent P4P poisoning defence, together with blockchain-assisted recording. The objective is to characterise their trade-offs in detection performance, poisoning mitigation, trust behaviour, auditability and application-level operational overhead rather than to claim universal poisoning resistance or production-scale blockchain deployment.

## 1.2 Contributions of study

The main contributions of this study are summarised as follows:

1) A lightweight cross-layer FL-IDS prototype is designed and evaluated under matched centralised and federated settings, including IID and Dirichlet-based non-IID client distributions, using NSL-KDD and CICIDS2017.
2) A trust-robust defence path combines multi-diagnostic update assessment, persistent trust, robust clipping as well as trust-weighted aggregation, and is evaluated alongside FedAvg, coordinate-wise Median as well as the recent P4P poisoning defence.
3) Trust diagnostics are evaluated not only through model performance but also through suspicious flags, trust evolution and aggregation weights, revealing the difficulty of distinguishing malicious updates from benign non-IID deviations.
4) Full-update and commitment-based blockchain modes are compared to quantify the trade-offs amongst auditability, local-update payload, transaction and runtime overhead.

# 2. Literature Review

## 2.1 Federated learning-based IDS

Practical IoT deployment remains constrained by privacy, computation, communication and resource limitations [1], [9], [10], [11], [12]. Recent energy-aware FL-IDS research further shows that communication volume, local computation, device capability and client availability can materially affect the feasibility of federated training in resource-constrained IoT environments [9].

Compared with centralised IDS training, federated learning provides an alternative by allowing participating clients to perform local training and exchange model updates rather than raw traffic data, thereby supporting collaborative learning while retaining local data at participating devices or organisations [2], [11], [13], [14], [15]. Nevertheless, federated IDS performance remains sensitive to data-related and system-level heterogeneity [9], [11], [12], [13], [16]. Singh *et al.* showed that class imbalance and non-IID distributions are important and distinct issues in Fed-IDS evaluation [13], while recent IoT-oriented FL research also identifies heterogeneous device capabilities and communication costs as practical deployment constraints [9]. Therefore, an effective FL-IDS must consider not only collaborative detection performance but also heterogeneous client data, unreliable updates and operational overhead.

## 2.2 Challenges in federated IDS

In federated IDS, the defence problem is complicated by non-IID data because benign clients may naturally produce updates that diverge from the majority and resemble adversarial behaviour [5], [11], [18]. FedMP similarly notes that anomaly-based defences can misidentify benign clients as malicious as the degree of non-IID heterogeneity increases, potentially degrading global performance [19]. Consequently, robust FL-IDS requires not only reducing the effect of harmful updates but also avoiding excessive suppression of legitimate heterogeneous clients [5], [19]. Privacy-preserving aggregation further complicates this problem because hiding individual updates can restrict the anomaly evidence available to the aggregator [17], [18], [20].

Recent defences, therefore, use multiple forms of update evidence rather than relying on a single statistical signal. CareFL evaluates client contributions to global loss optimisation through Shapley-value-based assessment [21], whereas FedMP combines update-magnitude control, direction-based filtering and reputation-weighted aggregation [19]. P4P further incorporates norm filtering, anomaly detection and temporal suspicion scoring specifically for poisoning defence in non-IID federated IoT intrusion detection [5]. The present study adopts a narrower threat scope by focusing on label-flipping data poisoning, comparing FedAvg, coordinate-wise Median and trust-robust aggregation, and separately benchmarking the proposed defence against P4P under matched experimental conditions rather than claiming general Byzantine-attack coverage.

## 2.3 Blockchain-assisted federated learning

Blockchain-assisted federated learning has been studied to enhance traceability, integrity, accountability and verification in distributed learning workflows [7], [22], [23]. In the specific context of IoT intrusion detection, Sarhan *et al.* proposed HBFL, in which a permissioned blockchain and smart contracts coordinate collaborative federated IDS operation and maintain transactional records for auditing and accounting [8].

However, blockchain-based recording and malicious-update detection address different security requirements. Blockchain can provide tamper-proof evidence that a model-related record was submitted or processed, but recording an update does not establish that the underlying update is benign or of high quality [6], [24]. Therefore, update diagnostics and robust aggregation remain necessary, even when blockchain is used as an audit layer [5], [6].

Blockchain integration also introduces operational costs associated with communication, computation, storage and transaction processing [7], [22], [25]. These costs are particularly relevant to lightweight IoT systems, where communication and computational resources are limited [9]. Accordingly, blockchain-assisted federated IDS design needs to make a trade-off between audit evidence retained by the system and the overhead caused by recording and verification process [6], [7].

## 2.4 Trust-aware robust aggregation

Trust- and reputation-aware mechanisms extend this process by incorporating client-level reliability information into selection or aggregation decisions. Al-Maslamani *et al.* [26] used reputation to evaluate reliable and unreliable FL workers and dynamically adapt worker selection under changing behaviour. Zhu *et al.* [6] similarly evaluated node reputation from model quality and used the resulting reputation values to determine aggregation weights in blockchain-assisted FL.

Trust-aware aggregation is conceptually different from conventional robust aggregation. Coordinate-wise Median replaces arithmetic averaging with the median value of each model-update dimension, thereby limiting the influence of extreme parameter values without maintaining persistent client histories [19]. These studies illustrate that robust FL defences can use statistical, behavioural or contribution-based evidence at different stages of aggregation [18], [19], [21], [24], [26].

Persistent trust can provide behavioural evidence across communication rounds, but it also introduces the risk of accumulating incorrect reliability assessments. Reputation-based FL research emphasises that worker behaviour can change over time and therefore, requires dynamic evaluation rather than a fixed reliability assumption [26]. At the same time, non-IID data complicates such evaluation, because legitimate client updates may deviate substantially from other benign updates [5], [19]. Therefore, trust-aware mechanisms should be evaluated not only through final model performance but also through their client-level decisions, including suspicious flags, trust-score evolution and aggregation weights.

## 2.5 Research gap

Recent literature covers several overlapping strands of this problem. FL-IDS surveys identify non-IID data, communication overhead, poisoning and resource constraints as continuing deployment challenges [11], [12], [15], while blockchain-FL surveys emphasise traceability and decentralised coordination together with added computation, communication and storage costs [7], [22]. P4P investigates poisoning defence under non-IID IoT conditions [5], HBFL integrates blockchain with collaborative federated IDS for auditable model exchange [8], and T-BFL combines blockchain-assisted FL with reputation-based aggregation under poisoning attacks [6]. However, these lines of work provide less evidence on the joint behaviour of lightweight IDS performance, severe non-IID heterogeneity, label-flipping participation, trust diagnostics, robust aggregation and application-level blockchain recording overhead within one controlled workflow [5], [6], [8], [11], [15], [22].

# 3. Research Methodology

## 3.1 Framework overview

This study designs and evaluates BC-TrustFedIDS, a lightweight blockchain-assisted federated learning prototype for binary intrusion detection. The methodology is organised around five controlled comparisons: centralised and federated training, IID and non-IID client distributions, benign and malicious clients, alternative aggregation strategies and execution with or without blockchain-assisted audit recording.

The prototype includes one central server and ten simulated clients. Unless explicitly stated otherwise, 50% of the clients are randomly selected in each communication round. The separate matched P4P comparison uses full participation of all ten clients to support P4P's multi-detector client-response analysis. Experiments use five local epochs and ten communication rounds. The framework supports an in-memory backend and a local EthereumTester backend to isolate the additional overhead associated with blockchain-assisted recording.

**Figure 1**
**BC-TrustFedIDS framework architecture and one-round workflow**

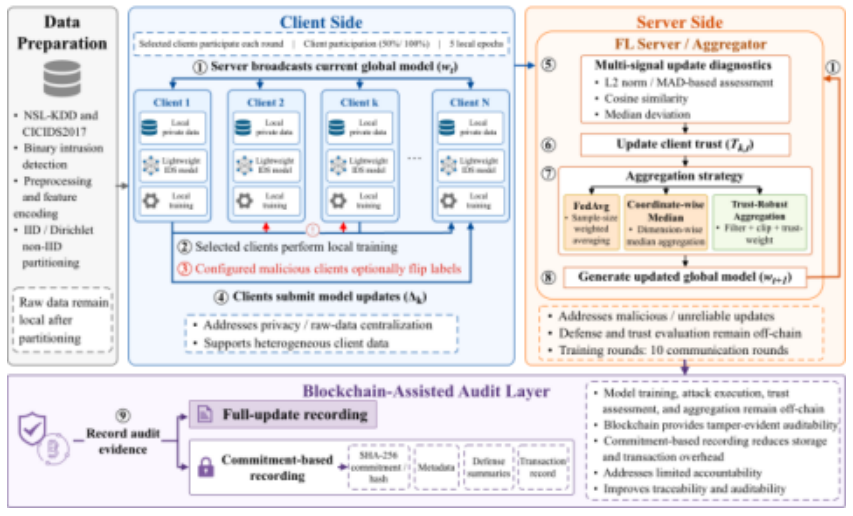

Figure 1 shows the one-round workflow of BC-TrustFedIDS. The framework separates data preparation, client-side local training, server-side update assessment as well as aggregation and blockchain-assisted audit recording. In each communication round, the server first broadcasts the global $w_t$ model to the selected clients, which train locally and optionally perform label flipping if configured as malicious. Submitted updates $\Delta_k$ are evaluated using magnitude, cosine-similarity and median-deviation diagnostics before trust updating and FedAvg, coordinate-wise Median, or trust-robust aggregation $w_{t+1}$ . Model-update and defence evidence can then be recorded using full-update or commitment-based blockchain recording, while training, attack execution, trust assessment and aggregation remain off-chain.

The methodological contribution lies in coupling multi-diagnostic update assessment, persistent trust, robust clipping and trust-weighted aggregation with commitment-based audit recording within one lightweight FL-IDS workflow.

## 3.2 Dataset and preprocessing

The study uses NSL-KDD and CICIDS2017 as binary intrusion-detection benchmarks. NSL-KDD attack categories are mapped into normal and attack classes, while CICIDS2017 BENIGN traffic is treated as normal and all attack records as anomalous.

Identifier-related fields are removed and categorical features are encoded; standardisation uses training-set statistics centrally and client-estimated global statistics in FL. For NSL-KDD, protocol_type, service, and flag are one-hot encoded, resulting in 122 model inputs. CICIDS2017 retains 84 numerical flow-level inputs after identifier-like fields are removed. NSL-KDD uses its predefined training and testing files.

CICIDS2017 is reduced to 250,000 records through stratified reservoir sampling and divided into 200,000 training and 50,000 testing samples. Exact duplicates based on the cleaned numerical features and binary labels were removed before stratified reservoir sampling. However, the CICIDS2017 data were split at the record level rather than by session or collection period. Therefore, possible overlap between related but non-identical traffic records cannot be excluded, and the results are interpreted as in-dataset performance under the prepared benchmark split.

## 3.3 Federated IDS design

The centralised baseline uses the same feature preparation and evaluation settings as the federated experiments, with SGD, a learning rate of 0.01, momentum of 0.9, batch size 32 and cross-entropy loss.

The same lightweight SingleLayer MLP architecture is used across experiments. The model consists of one hidden layer with 16 neurons and ReLU activation, followed by a two-unit output layer. The nn.Linear layers use PyTorch’s default initialisation, with a deterministic model-initialisation seed derived from each run’s master seed before global-model construction. Cross-entropy loss is applied directly to the logits. The model input has 84 features for CICIDS2017 and 122 features for NSL-KDD after pre-processing. This fixed architecture is used to isolate the effects of client-data distribution, malicious behaviour, aggregation strategy and blockchain recording.

Federated experiments include IID and class-wise Dirichlet non-IID partitions with $\alpha \in \{0.1,0.5,1.0\}$. Lower Dirichlet concentration is used to create increasingly uneven client label and sample distributions. The resulting experimental condition, therefore, represents coupled label-and-quantity heterogeneity. FedAvg serves as the baseline aggregation strategy, weighting participating clients according to their local sample sizes [3].

## 3.4 Malicious client and defence mechanism

The threat model assumes a trusted coordinating server and experiment configuration, while a configured subset of clients performs label-flipping data poisoning, a recognised form of poisoning in FL [4]. For the ten-client setting, ratios of 10%, 30% and 50% correspond to one, three and five malicious clients, respectively. During each malicious client's local training, binary labels are flipped from 0 to 1 and from 1 to 0; the evaluated configuration uses a flip rate of 1.0. The attack is applied to local training batches after client partitioning and does not directly modify the server, aggregation procedure, other clients or blockchain records.

Before aggregation, the trust mechanism evaluates each valid submitted update $\Delta_{k,t}$ from participating client $k$ at round $t$ using three complementary diagnostics. Let $m_t$ denote the coordinate-wise median of the participating updates. Update magnitude, directional consistency and median deviation are defined as

$$u_{k,t}=\left\|\Delta_{k,t}\right\|_2,\ s_{k,t}=\frac{\Delta_{k,t}^{T} m_t}{\left\|\Delta_{k,t}\right\|_2 \left\|m_t\right\|_2},\ d_{k,t}=\left\|\Delta_{k,t}-m_t\right\|_2 \quad (1)$$

Magnitude and median-deviation values are converted into robust deviation scores using median/MAD normalisation:

$$r_{k,t}^{(u)}=\frac{|u_{k,t}-\mathrm{med}(u_t)|}{1.4826\mathrm{MAD}(u_t)},\ r_{k,t}^{(d)}=\frac{|d_{k,t}-\mathrm{med}(d_t)|}{1.4826\mathrm{MAD}(d_t)} \quad (2)$$

The three diagnostics are combined through the following OR decision rule:

$$a_{k,t}=\mathrm{I}[r_{k,t}^{(u)}>3.5 \vee r_{k,t}^{(d)}>3.5 \vee s_{k,t}<0], (3)$$

The use of magnitude, direction and deviation-based evidence is consistent with prior robust FL approaches that evaluate update magnitude, cosine direction, anomaly evidence or historical reliability [5], [18], [19], [24].

Each client maintains a bounded trust score $T_{k,t} \in [0,1]$, initialised to 0.5. For participating clients, trust is updated as

$$T_{k,t+1}=\begin{cases}\max(0, T_{k,t}-0.25),\ a_{k,t}=1,\\ \min(1, T_{k,t}+0.05),\ a_{k,t}=0,\end{cases} \quad (4)$$

Non-participating clients retain their previous trust scores. Trust-based eligibility for the trust-robust aggregation path is then defined as

$$E_t=\{k \in S_t | T_{k,t+1} \geq 0.3\}, \quad (5)$$

where $S_t$ denotes the participating-client set.

Eligible updates are clipped coordinate-wise around their median using the configured MAD rule:

$$\Delta_{k,t}^{\mathrm{clip}}=\mathrm{clip}(\Delta_{k,t},\ m_t^{(e)}-2.5\ M_t^{(e)},\ m_t^{(e)}+2.5\ M_t^{(e)}), \quad (6)$$

Here, $m_t^{(e)}$ and $M_t^{(e)}$ denote the coordinate-wise median and median absolute deviation (MAD) of the eligible client updates in $E_t$, respectively.

The raw aggregation weight of each eligible client is determined jointly by its local sample size and updated trust score:

$$q_{k,t}=n_k T_{k,t+1}^{2},\ \tilde{q}_{k,t}=\frac{q_{k,t}}{\sum_{j \in E_t} q_{j,t}} \quad (7)$$

The client weights are normalised using a 0.4 cap with redistribution of the remaining weight over the eligible-client set. Let $q_{k,t}^{\widehat{\mathrm{cap}}}$ denote the resulting capped weight. The trust-robust global update is

$$\sum_{k \in E_t} \widehat{q_{k,t}^{\text{cap}}} \Delta_{k,t}^{\text{clip}} \quad (8)$$

If too few eligible clients remain, the method falls back to coordinate-wise Median. Persistent reliability assessment is consistent with reputation-based FL approaches that update client reliability across training rounds rather than treating it as static [6], [26].

FedAvg, coordinate-wise Median and trust-robust aggregation are compared under a fixed 30% label-flipping condition, with diagnostics, suspicious and filtering decisions, trust-score changes, malicious ground-truth identities as well as aggregation weights for subsequent diagnostic and audit analysis.

For recent-method comparison, P4P [5] was implemented as an independent server-side defence. P4P applies L2/MAD magnitude filtering, cosine responses to a probe formed from the difference between consecutive global-model vectors, ensemble anomaly detection using K-Means, DBSCAN and Isolation Forest as well as temporal suspicion scoring before equal averaging of trusted updates. The llocal implementation used the following fixed parameters: a MAD coefficient of 3.0, K-means with $K=2$, DBSCAN with $\epsilon=0.5$ and $\text{minPts} = 5$, Isolation Forest contamination of 0.1, temporal decay of 0.2 as well as suspicion threshold of 2.0. The implementation preserves the reported server-side defence logic but is evaluated within the matched experimental protocol of this study rather than as a replication of P4P's original experimental environment.

To examine dependence on this configuration, an additional matched sensitivity analysis was conducted under the severe non-IID condition ($\alpha = 0.1$) on both datasets using ten seeds. Two fixed profiles jointly varied the six trust-related parameters toward more lenient or stricter client treatment while preserving the dataset, partition, malicious-client identities, initial model, training settings, participation schedule and attack trajectory for each matched seed. For the Lenient/Default/Strict profiles, respectively, initial trust was set to 0.60/0.50/0.40, suspicious-update penalty magnitude to 0.15/0.25/0.35, benign-update reward to 0.10/0.05/0.02, exclusion threshold to 0.20/0.30/0.40, MAD clipping factor to 3.50/2.50/1.50, and maximum normalised aggregation weight to 0.50/0.40/0.30. Because the six parameters were varied jointly, this analysis evaluates configuration-level sensitivity and does not isolate the causal effect of any individual parameter or identify an optimal setting.

A separate component ablation was also performed by disabling the influence of persistent trust on client eligibility and aggregation weights while retaining the update diagnostics, MAD clipping, sample-size weighting, and the 0.40 weight cap. Trust values continued to be updated and logged for diagnostic purposes only. This ablation was used to distinguish the behavioural contribution of persistent trust from the remaining robust-update processing.

## 3.5 Blockchain-assisted audit recording

The blockchain component is implemented as an optional audit-recording and workflow-integrity layer, while model training, aggregation, attack execution and trust evaluation remain off-chain.

Two recording modes are evaluated. Full-update recording directly records serialised model updates, whereas commitment-based recording keeps the serialised payload off-chain and records SHA-256 commitments and associated metadata on-chain. Related blockchain-assisted FL designs retain learning computation off-chain while using blockchain for commitments, model provenance, verification, or training evidence [23], [24], [25].

The evaluation measures logged local-update argument size, gas usage, transaction-related cost and runtime. For local-update transactions, the logged payload field records either the serialised model argument in full-update mode or the SHA-256 digest argument in commitment mode.

The EthereumTester backend is used only as a local blockchain execution environment. Therefore, the reported measurements represent prototype-level audit-recording overhead and do not represent public-blockchain consensus cost, confirmation latency or deployment-scale performance.

## 3.6 Experimental setup and evaluation metrics

The evaluation covers detection performance, efficiency, malicious-client robustness, trust behaviour and blockchain-recording overhead. Experiments comprise centralised baselines, clean IID FL, Dirichlet-based non-IID FL, label-flipping attacks, aggregation-defence comparisons and blockchain-recording comparisons. Unless explicitly varied, FL experiments use ten clients, five participating clients per round, ten communication rounds, five local epochs, batch size 32, learning rate 0.01, momentum 0.9, and the SingleLayer MLP.

The matched P4P comparison was evaluated separately with all ten clients participating in every round. Three of ten clients performed binary label flipping with a flip rate of 1.0, and Dirichlet partitions used $\alpha \in \{1.0, 0.5, 0.1\}$. FedAvg, coordinate-wise Median, P4P and BC-TrustFedIDS used identical client partitions, malicious-client identities, initial models, optimisation settings and ten matched seeds. Blockchain recording was disabled for this comparison so that only server-side defence and aggregation behaviour can be evaluated.

Detection performance is evaluated using accuracy, precision, recall, F1-score, false-positive rate (FPR) and false-negative rate (FNR), with F1-score used as the primary endpoint for cross-method comparison. For efficiency evaluation, model size, parameter count, training/inference time and federated latency have been used. Robustness analysis has been examined under attacked and defended aggregation conditions, while trust analysis used diagnostic decisions, trust evolution, filtering outcomes and aggregation weights. Blockchain overhead is evaluated using logged local-update argument size, gas, transaction-related cost and runtime.

# 4. Results and Discussion

## 4.1 Experimental overview and baseline results

The BC-TrustFedIDS prototype was evaluated as an integrated experimental pipeline covering centralised and federated learning, heterogeneous client partitioning, malicious-client simulation, aggregation strategies, trust management and blockchain-assisted recording. The experiment records preserve the dataset, configuration, random seed, attack condition, aggregation method and recording mode associated with each reported result.

**Table 1**
**Centralised versus federated clean baseline**

| Dataset | Method | Parameters | Model size (B) | F1 | FPR | FNR |
|---|---|---|---|---|---|---|
| CICIDS2017 | Centralised | 1394 | 5576 | 0.995 ± 0.000 | 0.001 ± 0.000 | 0.007 ± 0.000 |
| CICIDS2017 | Clean IID FedAvg | 1394 | 5576 | 0.995 ± 0.000 | 0.001 ± 0.000 | 0.008 ± 0.001 |
| NSL-KDD | Centralised | 2002 | 8008 | 0.791 ± 0.020 | 0.067 ± 0.012 | 0.312 ± 0.024 |
| NSL-KDD | Clean IID FedAvg | 2002 | 8008 | 0.789 ± 0.001 | 0.073 ± 0.001 | 0.313 ± 0.001 |

The centralised baseline is used as a reference point for the subsequent federated experiments. As shown in Table 1, the centralised CICIDS2017 model achieved an F1-score of 0.995±0.000, whereas the NSL-KDD baseline achieved 0.791±0.020. The corresponding clean IID FedAvg results were 0.995±0.000 and 0.789±0.001, respectively, giving F1 differences of only −0.001 and −0.003.

The difference between the two datasets should be interpreted as dataset-specific behaviour rather than as a direct comparison of dataset difficulty. The near-saturated CICIDS2017 result suggests that the prepared binary split is highly separable for the lightweight model. Although exact duplicates were removed, no session-aware or collection-period-disjoint holdout procedure was applied. Therefore, this result should not be interpreted as evidence of cross-session or cross-period generalisation. High performance on established IDS benchmarks does not necessarily translate to unseen or operational IoT traffic because benchmark-based IDS performance remains dependent on the dataset, traffic environment and evaluation setting [27]. The CICIDS2017 result is, therefore, treated as an in-dataset reference for the subsequent controlled comparisons.

The SingleLayer MLP remained small in both experiments, with 1,394 parameters (5,576 bytes) for CICIDS2017 and 2,002 parameters (8,008 bytes) for NSL-KDD. These measurements support its use as a lightweight experimental baseline, but do not imply that it is better than deeper IDS architectures.

## 4.2 Federated learning performance under IID and non-IID conditions

The clean IID FedAvg baseline evaluates whether distributing training across simulated clients affects endpoint detection performance under balanced client distributions. As shown in Table 1, the federated endpoint remained close to the centralised baseline on both datasets. This result provides evidence that the prototype preserves most centralised performance under the favourable IID condition, but it does not establish general equivalence between centralised and federated learning.

For non-IID experiments, class-wise Dirichlet partitions with $\alpha \in \{1.0, 0.5, 0.1\}$ were introduced, with lower $\alpha$ producing increasingly uneven client sample quantities and class proportions.

**Figure 2**
**Detection performance under IID and Non-IID partitions**

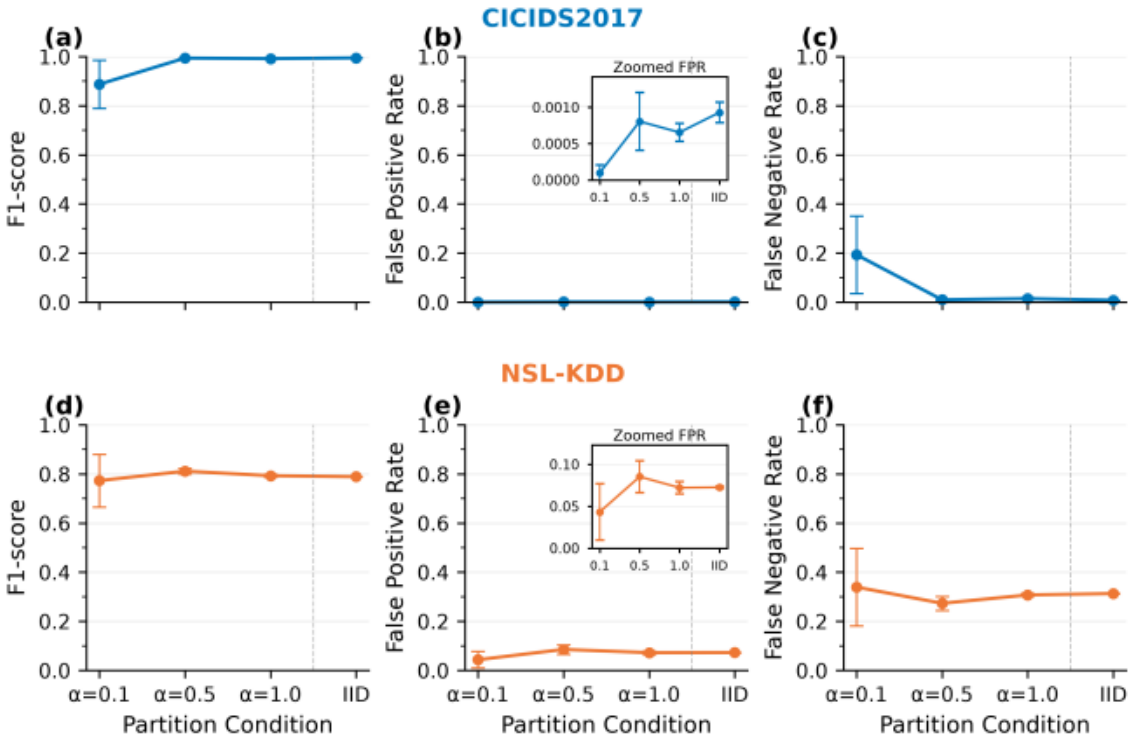

Figure 2 shows that the realised coupled non-IID heterogeneity affected the two datasets differently. For CICIDS2017, $\alpha = 1.0$ and $\alpha = 0.5$ remained close to the IID baseline, while $\alpha = 0.1$ reduced the mean F1-score to 0.887. The degradation was primarily associated with recall decreasing from 0.992 to 0.807 and FNR increasing from 0.008 to 0.193, while the F1 standard deviation increased from 0.000 to 0.098.

For NSL-KDD, when $\alpha = 0.1$, mean F1 decreased to 0.773 and the F1 standard deviation increased to 0.108, showing stronger seed sensitivity under severe heterogeneity. The $\alpha = 0.5$ condition achieved a higher mean F1-score (0.811), but lower precision and higher FPR, indicating a precision-recall trade-off rather than a general benefit from non-IID data.

Overall, the experiments do not reveal a simple monotonic relationship between $\alpha$ and endpoint performance. The most significant effect occurred under $\alpha=0.1$, where both datasets showed higher run-to-run variability. This trend is consistent with prior evidence that non-IID distributions generate heterogeneous local updates and can impair FL convergence and model performance [3]. Because the implemented partition simultaneously changes label proportions and client sample quantities, however, the observed degradation cannot be attributed to either source of heterogeneity independently.

## 4.3 Robustness against malicious clients and comparison with recent approaches

The label-flipping experiments evaluate malicious-client ratios of 10%, 30%, and 50% under the fixed FL configuration. Each attacked condition is compared with the corresponding clean FedAvg result using the same dataset partition and evaluation settings. Figure 3 illustrates the effect of increasing malicious-client ratios on F1, FPR and FNR under IID and non-IID conditions.

**Figure 3**
**Detection performance under label-flipping attacks**

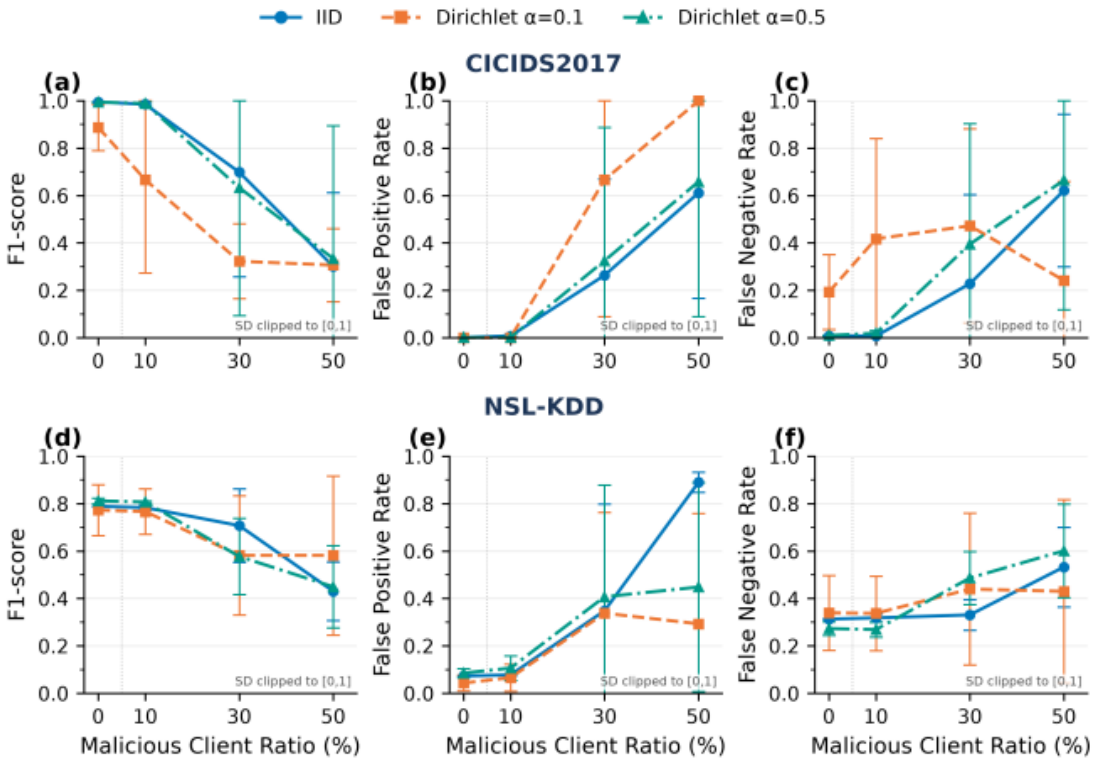

The trends in Figure 3 indicate that increasing the malicious-client ratio generally degraded non-defended FedAvg. Under CICIDS2017 IID, mean F1 decreased from 0.985 to 0.698 and 0.301; and the same trend was observed on NSL-KDD, from 0.783 to 0.707 and 0.430. Under non-IID partitions, the trend was less regular, because only five clients participated in each round and client sample sizes were highly uneven. Therefore, the configured malicious-client ratio does not correspond to a fixed aggregation weight.

For example, for NSL-KDD at $\alpha=0.1$, F1 remained at 0.582 for both 30% and 50% malicious ratios. Some attacked settings also showed misleadingly high recall with excessive FPR. For example, CICIDS2017 at $\alpha=0.1$ and 50% malicious clients reached recall 0.759 but FPR 1.000. Therefore, the robustness is evaluated jointly using F1, FPR and FNR. The finding is limited to binary label-flipping data poisoning [4], [5].

Under the 30% label-flipping condition, coordinate-wise Median provided the most consistent descriptive recovery in the original partial-participation comparison, while trust-robust aggregation also improved performance in several conditions. The advantage of both defences was diminished under severe heterogeneity. These results show that neither defence removed the combined effect of poisoning and severe non-IID heterogeneity. Median and trust-robust aggregation should, therefore, be interpreted as mitigation mechanisms rather than universal poisoning defences.

For the primary F1 endpoint, Table 2 shows that no method dominated all matched conditions. On NSL-KDD, BC-TrustFedIDS obtained mean F1 values of 0.789 and 0.781 at $\alpha=1.0$ and $\alpha=0.5$, respectively, whereas under $\alpha=0.1$ its mean F1 was 0.605 compared with 0.620 for attacked FedAvg. *On CICIDS2017,* Median, P4P and BC-TrustFedIDS all remained close to 0.99 under $\alpha=1.0$ and $\alpha=0.5$, while under $\alpha=0.1$ BC-TrustFedIDS achieved mean F1 of 0.746 compared with 0.615 for Median, 0.384 for FedAvg and 0.374 for P4P.

Under $\alpha=0.1$, however, all methods showed substantial seed-level variability. The higher mean F1 of BC-TrustFedIDS under both severe partitions should, therefore, be interpreted descriptively rather than as evidence of general superiority over P4P.

**Table 2**
**Ten-seed matched comparison of BC-trustFedIDS, P4P and aggregation baselines**

| Dataset | $\alpha$ | FedAvg | Median | P4P | BC-TrustFedIDS |
|---|---|---|---|---|---|
| NSL-KDD | 1.0 | 0.766 ± 0.033 | 0.778 ± 0.013 | 0.781 ± 0.014 | **0.789 ± 0.016** |
| NSL-KDD | 0.5 | 0.778 ± 0.046 | 0.775 ± 0.013 | 0.772 ± 0.014 | **0.781 ± 0.015** |
| NSL-KDD | 0.1 | **0.620 ± 0.197** | 0.560 ± 0.330 | 0.489 ± 0.319 | 0.605 ± 0.255 |
| CICIDS2017 | 1.0 | 0.808 ± 0.263 | 0.990 ± 0.004 | 0.994 ± 0.002 | 0.994 ± 0.002 |
| CICIDS2017 | 0.5 | 0.663 ± 0.294 | 0.988 ± 0.004 | **0.991 ± 0.003** | 0.990 ± 0.007 |
| CICIDS2017 | 0.1 | 0.384 ± 0.362 | 0.615 ± 0.267 | 0.374 ± 0.337 | **0.746 ± 0.225** |

***Note:*** *Values are final-round F1 mean ± sample SD across ten matched seeds. All ten clients participated in each round, three clients performed binary label flipping, and blockchain recording was disabled.*

Statistical comparisons further showed that the cross-method differences were strongly scenario-dependent. The Friedman test detected an overall statistically significant effect for CICIDS2017 at $\alpha=1.0$ ($p = 5.89 \times 10^{-6}$) and $\alpha=0.5$ ($p = 2.65 \times 10^{-5}$), whereas the corresponding tests for the three evaluated NSL-KDD conditions and CICIDS2017 at $\alpha= 0.1$ were not significant at the 0.05 level. Prespecified paired Wilcoxon comparisons with within-scenario Holm correction for multiple comparison identified several significant BC-TrustFedIDS comparisons, including the three NSL-KDD $\alpha= 1.0$ comparisons, BC-TrustFedIDS versus FedAvg and Median at CICIDS2017 $\alpha= 1.0$, versus FedAvg at $\alpha= 0.5$ and versus P4P at $\alpha= 0.1$. These tests provide scenario-specific comparative evidence and are not interpreted as demonstrating general superiority across datasets or heterogeneity levels.

## 4.4 Trust configuration sensitivity and persistent-trust ablation

To examine whether the observed BC-TrustFedIDS behaviour depended strongly on the fixed trust configuration, the Default setting was compared with jointly more Lenient and Strict profiles under the severe $\alpha = 0.1$ condition. Ten matched seeds were evaluated for each dataset, while dataset files, client partitions, malicious-client identities, initial models, attack trajectories, participation schedules and training settings were preserved across each matched comparison. The six trust-related parameters were varied jointly; therefore, this experiment evaluates configuration-level sensitivity rather than the independent causal effect or optimality of any individual parameter.

Endpoint F1 remained highly variable. On NSL-KDD, the mean paired F1 differences relative to Default were +0.063 for Lenient (95% CI −0.186 to 0.311) and −0.059 for Strict (95% CI −0.203 to 0.085). On CICIDS2017, the corresponding differences were +0.033 (95% CI −0.117 to 0.182) and −0.141 (95% CI −0.364 to 0.082). All four confidence intervals included zero, so these observations do not identify a consistently better trust configuration at ten seeds.

Client-treatment behaviour was nevertheless strongly configuration-sensitive. On NSL-KDD, the mean pure malicious/benign trust-filtering rates changed from 0.537/0.367 under Default to 0.137/0.069 under Lenient and 0.760/0.416 under Strict. On CICIDS2017, the corresponding rates changed from 0.610/0.416 to 0.223/0.110 and 0.773/0.566. Median-fallback frequency also changed from 0.34 under Default to 0.00 under Lenient and 0.48 under Strict on NSL-KDD as well as from 0.42 to 0.05 and 0.70 on CICIDS2017. Thus, although the paired endpoint-F1 effects remained uncertain, the trust configuration materially altered client filtering and fallback behaviour.

A separate NoTrust ablation examined the contribution of persistent trust-based eligibility and trust-squared weighting while retaining suspicious-update diagnostics, MAD clipping, sample-size weighting and the 0.40 normalised-weight cap. On NSL-KDD, the mean paired NoTrust-minus-Default F1 difference was +0.018 (95% CI −0.238 to 0.274); on CICIDS2017 it was −0.258 (95% CI −0.521 to 0.005). Neither confidence interval excluded zero. However, removing persistent trust eliminated pure trust-based filtering and the observed Median fallback in all twenty NoTrust runs, while suspicious-update diagnostics remained active. Persistent trust, therefore, had a clear effect on client treatment under the evaluated protocol, whereas its contribution to final F1 remained uncertain at ten seeds.

## 4.5 Trust-based diagnostics and client Treatment

The trust mechanism records suspicious flags, trust-score changes, filtering decisions and aggregation weights, with trust updated only for participating clients.

Trust intervention became more frequent under the strongest heterogeneity, but higher intervention rates do not demonstrate more accurate attacker identification.

**Table 3**
**Diagnostic agreement with malicious identities**

| Dataset | Partition | Precision | Recall |
| --- | --- | --- | --- |
| CICIDS2017 | $\alpha=0.1$ | 0.405 | 0.378 |
| CICIDS2017 | $\alpha=0.5$ | 0.656 | 0.467 |
| CICIDS2017 | IID | 0.697 | 0.511 |
| NSL-KDD | $\alpha=0.1$ | 0.329 | 0.511 |
| NSL-KDD | $\alpha=0.5$ | 0.472 | 0.378 |
| NSL-KDD | IID | 0.686 | 0.533 |

Table 3 shows partial but limited alignment between suspicious flags and the configured malicious identities. Diagnostic precision ranged from 0.329 to 0.697 and diagnostic recall ranged from 0.378 to 0.533. Under IID conditions, precision reached 0.697 for CICIDS2017 and 0.686 for NSL-KDD. Under $\alpha=0.1$, precision decreased to 0.405 and 0.329, respectively, because false-positive suspicious flags increased substantially.

This reduction in precision can be explained by the realised client partitions: under severe non-IID conditions, benign clients may contain very small or strongly class-dominated local datasets, resulting in updates that differ from the median in magnitude or direction even without malicious behaviour. Recent studies report the same fundamental ambiguity: non-IID benign updates may naturally diverge and resemble adversarial behaviour [5], and increasing heterogeneity can cause anomaly-based defences to misidentify benign clients [19].

Diagnostic recall also remained below 0.533 in every condition, meaning that many configured malicious submissions did not satisfy the suspicious-update rule. The suspicious flag should, therefore, be interpreted as an update-anomaly indicator.

**Figure 4**
**Trust-score evolution across rounds**

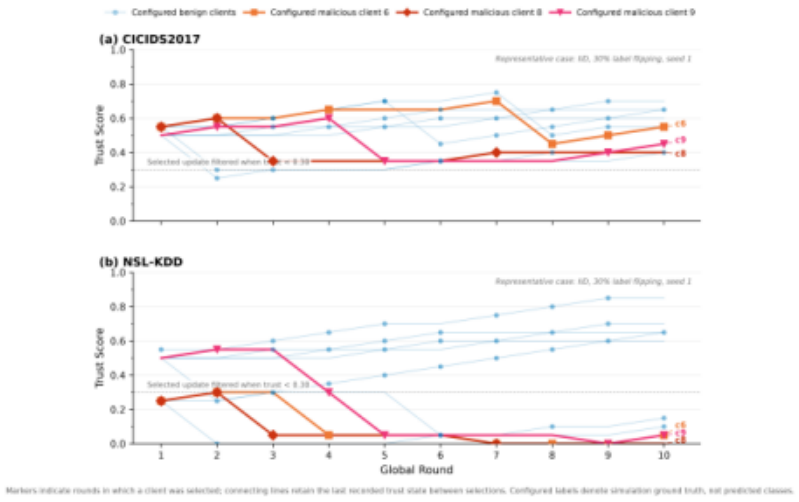

Figure 4 further supports this interpretation. Malicious and benign trajectories were not fully separated, and some benign clients experienced temporary trust decreases. This behaviour is consistent with Table 3 and with reputation-based FL research showing that client reliability is dynamic rather than a fixed property [26].

The trust mechanism, therefore, contributes differentiated client treatment and diagnostic evidence through suspicious flags, trust trajectories, filtering decisions and aggregation weights. It does not itself provide blockchain auditability; rather, these client-level decisions can subsequently be retained by the blockchain-assisted audit layer. Its role should, therefore, be characterised as a heuristic accountability and weighting mechanism rather than a reliable attacker-identification system.

## 4.6 Blockchain auditability and system overhead

The blockchain component was evaluated as an optional layer for recording audit logs. Update references, defence evidence and workflow information were stored on the blockchain, while model training, aggregation, trust evaluation and attack execution were kept off-chain. Table 4 summarises the logged local-update payload, gas usage and transaction fees for the two blockchain recording modes.

**Table 4**
**Blockchain recording cost**

| Dataset | Mode | Payload (B/tx) | Gas | Fee (ETH) |
| --- | --- | --- | --- | --- |
| CICIDS2017 | commitment | 32 | 163151.2 | 0.000163 |
| CICIDS2017 | full | 5,576 | 251513.0 | 0.000252 |
| NSL-KDD | commitment | 32 | 187558.7 | 0.000188 |
| NSL-KDD | full | 8,008 | 315349.6 | 0.000315 |

**Note:** *Payload is the model or digest per local-update transaction; gas and fee are EthereumTester-based.*

As shown in Table 4, for local-update transactions, the instrumented payload field recorded either the serialised model argument in full-update mode or the SHA-256 digest argument in commitment mode. The resulting values were 5,576 B per local-update transaction for CICIDS2017 and 8,008 B for NSL-KDD in full-update mode, compared with 32 B in commitment mode. Each main storage-mode run contained 50 such local-update transactions.

These measurements represent only logged local-update payload bytes. They exclude ABI framing, epoch and sample-count arguments, other blockchain calls, transaction-envelope bytes, event-log bytes as well as persistent EVM storage. Therefore, they should not be interpreted as total on-chain storage or complete transaction size.

Commitment mode substantially reduced the model-related local-update argument retained in the blockchain call, but the present instrumentation does not measure the complete blockchain footprint.

Table 5 further summarises the runtime overhead of commitment-based and full-update recording under FedAvg and trust-robust aggregation.

**Table 5**
**Blockchain runtime overhead**

| Dataset | Aggregation | Recording mode | Round time (s) | Receipt time (s) |
| --- | --- | --- | --- | --- |
| CICIDS2017 | fedavg | commitment | 3.764 ± 0.010 | 0.043 ± 0.046 |
| CICIDS2017 | fedavg | full | 4.074 ± 0.006 | 0.072 ± 0.058 |
| CICIDS2017 | trust_robust | commitment | 3.894 ± 0.042 | 0.043 ± 0.046 |
| CICIDS2017 | trust_robust | full | 4.233 ± 0.080 | 0.072 ± 0.058 |
| NSL-KDD | fedavg | commitment | 2.679 ± 0.012 | 0.048 ± 0.062 |
| NSL-KDD | fedavg | full | 3.215 ± 0.079 | 0.090 ± 0.080 |
| NSL-KDD | trust_robust | commitment | 2.822 ± 0.064 | 0.048 ± 0.062 |
| NSL-KDD | trust_robust | full | 3.258 ± 0.058 | 0.090 ± 0.080 |

**Note:** *Values are reported as mean ± sample SD across matched seeds 1, 2 and 3.*

The runtime results in Table 5 show that full-update recording generally produced higher round times than commitment-based recording, consistent with the additional data handling required for storing complete model updates. Transaction receipt times remained small in the local environment, but they do not represent public-network confirmation latency.

Figure 5, therefore, indicates that commitment-based recording provides a lighter application-level audit path, reflecting the broader blockchain-FL trade-off between auditability and blockchain overhead. These measurements were obtained using EthereumTester and thus, represent prototype-level recording overhead rather than public Ethereum transaction fees, consensus latency, finality or production-scale performance.

**Figure 5**
**Recording mode runtime overhead**

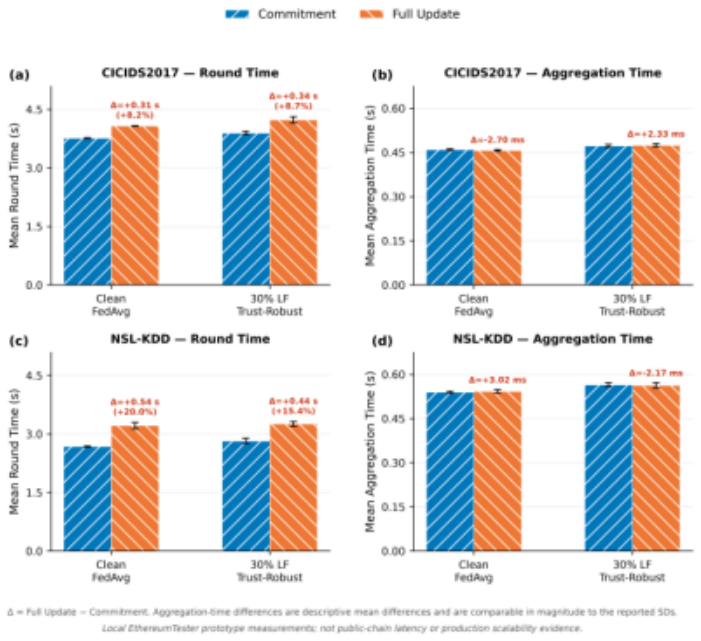

## 4.7 Discussion of findings

The experimental evidence positions BC-TrustFedIDS as a controlled cross-layer prototype rather than a production IDS or universal FL defence.

First, severe non-IID conditions increased performance variability, consistent with prior evidence that non-IID data can produce uneven local updates and affect FL convergence and performance [3], [12], [13], [14], [16]. Because the implemented Dirichlet partition simultaneously changes client label proportions and sample sizes, the observed effects cannot be attributed independently to label-distribution heterogeneity or client-size imbalance.

Second, label flipping generally degraded non-defended FedAvg as malicious participation increased, although the effect depended on partial client participation and heterogeneous sample sizes. Because only five clients participate per round in the original attack-ratio experiments, the configured malicious-client ratio does not represent a fixed malicious aggregation weight. Recent FL-IDS studies likewise show that poisoning impact and defence effectiveness vary with adversarial participation and non-IID intensity [5].

Third, trust diagnostics provided suspicious flags, trust trajectories, filtering decisions and aggregation weights, yet precision decreased substantially under $\alpha=0.1$. This agrees with prior robust-FL evidence showing that heterogeneous benign updates may diverge substantially and become difficult to distinguish from malicious behaviour [5], [18], [19]. Persistent trust can retain behavioural history [26], but the present results indicate that trust should be treated as weighting and accountability evidence rather than proof of attacker identity. The sensitivity and NoTrust analyses showed substantial changes in client filtering and fallback behaviour, while the paired F1 effects remained uncertain.

Fourth, commitment-based blockchain recording reduced the logged local-update model argument compared with full-update recording. This supports the blockchain-FL trade-off between traceability and additional storage, computation and transaction overhead [7], [8], [22], [25]. However, blockchain preserves record integrity rather than model correctness and cannot establish whether an off-chain update is benign [6].

Overall, the evaluated components provide different forms of evidence: IDS metrics reflect detection effectiveness, robust aggregation reflects mitigation of the evaluated label-flipping attack, trust diagnostics describe client treatment and blockchain records preserve audit evidence. Success in one dimension does not imply success in the others.

The findings remain limited by two benchmark datasets, binary classification, ten simulated clients, one primary poisoning attack, coupled label-and-quantity heterogeneity and a local EthereumTester backend. Benchmark results may not generalise directly to real IoT environments [27], while practical FL-IDS deployment also involves heterogeneous devices and communication constraints [9]. Therefore, the study supports prototype-level feasibility rather than universal poisoning resistance or production-scale deployment.

# 5. Conclusion

This study presented BC-TrustFedIDS, a lightweight blockchain-assisted trust-aware federated learning framework for IoT intrusion detection. The framework integrates federated training, trust-aware aggregation and blockchain-assisted audit recording within a unified prototype-level workflow, jointly evaluating data heterogeneity, malicious-client behaviour, aggregation strategies and recording overhead.

The results show that clean IID federated learning remained close to centralised performance, while severe non-IID conditions increased instability. Label flipping degraded non-defended FedAvg, whereas coordinate-wise Median provided the most consistent mitigation under the evaluated 30% attack condition in the original partial-participation comparison. In the separate matched comparison with P4P, no method dominated all conditions. Trust-robust aggregation provided client-level diagnostic evidence through suspicious flags, trust changes and aggregation weights, but did not reliably identify malicious clients under severe heterogeneity. Commitment-based recording substantially reduced the logged local-update argument size and lowered measured transaction overhead compared with full-update recording.

Overall, the study provides a controlled evaluation of the trade-offs amongst detection performance, malicious-client mitigation, client treatment and blockchain-assisted auditability. The findings remain limited by benchmark datasets, simulated clients, binary classification, one primary poisoning attack, coupled label-and-quantity distribution and local EthereumTester execution. Future work should evaluate broader attacks and datasets, larger-scale or device-based deployments, adaptive trust mechanisms and stronger privacy and blockchain deployment mechanisms.

# Funding Support

This research is financially supported by Xiamen University Malaysia, project code: XMUMRF/2022-C10/IECE/0043.

# Ethical Statement

This study does not contain any studies with human or animal subjects performed by any of the authors.

# Conflicts of Interest

The authors declare that they have no conflicts of interest to this work.

# Data Availability Statement

The data that support the findings of this study, i.e. NSL-KDD and CICIDS2017 datasets, are openly available in Kaggle repositories at https://www.kaggle.com/datasets/hassan06/nslkdd and https://www.kaggle.com/datasets/chethuhn/network-intrusion-dataset, respectively.

# Author Contribution Statement

Chen Yuyin: Conceptualization, Methodology, Software, Formal analysis, Investigation, Visualization, Writing – original draft; Mohammad Riyaz Belgaum:

Writing – review & editing, Supervision, Visualization; Saad Ahmed Sazan: Methodology, Validation, Project administration; Mahdi H. Miraz: Writing – review & editing, Project administration, Supervision, Funding acquisition.